\documentclass[twocolumn,aps,prc,superscriptaddress,nofootinbib,floatfix]{revtex4-2}

\usepackage[T1]{fontenc}
\usepackage[utf8]{inputenc}
\usepackage{lmodern}
\usepackage{amsmath,amssymb,bm}
\usepackage{graphicx}
\usepackage{xcolor}
\usepackage[colorlinks=true,linkcolor=blue,citecolor=blue,urlcolor=blue]{hyperref}
\usepackage{braket}
\usepackage{microtype}

\graphicspath{{figs/}{./}}

\usepackage{tikz,xcolor,hyperref}

\definecolor{lime}{HTML}{A6CE39}
\DeclareRobustCommand{\orcidicon}{
	\begin{tikzpicture}
	\draw[lime, fill=lime] (0,0) 
	circle [radius=0.16] 
	node[white] {{\fontfamily{qag}\selectfont \tiny ID}};
	\draw[white, fill=white] (-0.0625,0.095) 
	circle [radius=0.007];
	\end{tikzpicture}
	\hspace{-2mm}
}
\foreach \x in {A, ..., Z}{%
	\expandafter\xdef\csname orcid\x\endcsname{\noexpand\href{https://orcid.org/\csname orcidauthor\x\endcsname}{\noexpand\orcidicon}}
}
\foreach \x in {A, ..., Z}{%
	\expandafter\xdef\csname orcid\x\endcsname{\noexpand\href{https://orcid.org/\csname orcidauthor\x\endcsname}{\noexpand\orcidicon}}
}

\begin{document}
\title{Probing vorticity evolution in heavy-ion collisions with multi-strange hyperons}

\author{Dai-Neng Liu\orcidA{}}
\email{Contact author: dnliu17@fudan.edu.cn}
\affiliation{Key Laboratory of Nuclear Physics and Ion-beam Application (MOE), Institute of Modern Physics, Fudan University, Shanghai 200433, China}
\affiliation{Shanghai Research Center for Theoretical Nuclear Physics, NSFC and Fudan University, Shanghai 200438, China}
\affiliation{Institut f\"ur Theoretische Physik, Goethe-Universit\"at Frankfurt, Max-von-Laue-Str.~1, D-60438 Frankfurt am Main, Germany}

\author{Jan Steinheimer\orcidB{}}
\email{Contact author: j.steinheimer-froschauer@gsi.de}
\affiliation{GSI Helmholtzzentrum f\"ur Schwerionenforschung GmbH, Planckstr. 1, D-64291 Darmstadt, Germany}
\affiliation{Frankfurt Institute for Advanced Studies, Ruth-Moufang-Str. 1,  60438 Frankfurt am Main, Germany}

\author{Kai-Jia Sun\orcidC{}}
\email{Contact author: kjsun@fudan.edu.cn}
\affiliation{Key Laboratory of Nuclear Physics and Ion-beam Application (MOE), Institute of Modern Physics, Fudan University, Shanghai 200433, China}
\affiliation{Shanghai Research Center for Theoretical Nuclear Physics, NSFC and Fudan University, Shanghai 200438, China}

\author{Jin-Hui Chen\orcidD{}}
\email{Contact author: chenjinhui@fudan.edu.cn}
\affiliation{Key Laboratory of Nuclear Physics and Ion-beam Application (MOE), Institute of Modern Physics, Fudan University, Shanghai 200433, China}
\affiliation{Shanghai Research Center for Theoretical Nuclear Physics, NSFC and Fudan University, Shanghai 200438, China}

\author{Yu-Gang Ma\orcidE{}}
\email{Contact author: mayugang@fudan.edu.cn}
\affiliation{Key Laboratory of Nuclear Physics and Ion-beam Application (MOE), Institute of Modern Physics, Fudan University, Shanghai 200433, China}
\affiliation{Shanghai Research Center for Theoretical Nuclear Physics, NSFC and Fudan University, Shanghai 200438, China}
\affiliation{School of Physics, East China Normal University, Shanghai 200241, China}

\author{Marcus Bleicher\orcidF{}}
\email{Contact author: bleicher@itp.uni-frankfurt.de}
\affiliation{Institut f\"ur Theoretische Physik, Goethe-Universit\"at Frankfurt, Max-von-Laue-Str.~1, D-60438 Frankfurt am Main, Germany}
\affiliation{Helmholtz Research Academy Hesse for FAIR (HFHF), GSI Helmholtzzentrum f\"ur Schwerionenforschung GmbH, Campus Frankfurt, Max-von-Laue-Str.~12, 60438 Frankfurt am Main, Germany}

\date{\today}

\begin{abstract}
The vorticity of non-central heavy-ion collisions decreases with time, making the global polarization of early-emission particles larger than that of later emitted ones. The freeze-out hierarchy of (multi-)strange hyperons therefore offers an opportunity to obtain time differential information on the evolution of the created vorticity. Using the UrQMD model to describe thermal-vorticity-induced polarization, we study the effective temperature, global polarization, and vorticity of $\Lambda$, $\Xi^-$, and $\Omega^-$ hyperons in Au+Au reactions at $\sqrt {s_{NN}}=7.7$ GeV. It is found that the global polarization of $\Omega^-$ hyperon is larger than that of $\Xi^-$ and $\Lambda$ hyperons, not only due to the higher spin of $\Omega$ hyperon ($S_\Omega = 3/2$) but more importantly due to its earlier decoupling time, carrying information from the earlier stages of the reaction. This emission hierarchy allows to infer the vorticity at different times of the evolution from the temperature and the (measured) global polarization via $\omega \approx 2 T\mathcal{P}$. 
\end{abstract}

\maketitle

\section{Introduction}
The collision of heavy ions at relativistic energies allows to explore the properties of ultra-hot and dense strongly interacting matter. Quantum-Chromo-Dynamics (QCD) suggests that at sufficiently high temperatures and/or densities a new state of matter, called the Quark-Gluon-Plasma (QGP) may be formed~\cite{Heinz:2000bk,BRAHMS:2004adc,PHOBOS:2004zne,STAR:2005gfr,PHENIX:2004vcz,ALICE:2005vhb}. With the advent of polarization measurements it has become possible to use the system's angular momentum to probe the collective behavior of QCD-matter in heavy-ion collisions. Recent data by the STAR experiment have shown that collisions of Gold nuclei at RHIC created matter with the largest vorticity $\omega$ (in non-relativistic terms $\boldsymbol{\omega} \sim \nabla \times \boldsymbol{v}$) in the laboratory \cite{STAR:2017ckg}. 
Through spin-vorticity or spin-orbital coupling, particles with spin are polarized and this global polarization can be observed in heavy-ion collisions experiments from several GeV up to TeV collision energies \cite{Liang:2004ph,Liang:2004xn,Becattini:2007sr,Becattini:2013fla,Csernai:2014ywa,Xie:2016fjj,STAR:2018gyt,ALICE:2019aid,ALICE:2019onw,STAR:2022fan,Niida:2024ntm,Chen:2024afy,Sun:2025oib,Zheng:2025ngn,Liu:2026twp,Liu:2026lny}. 

Generally, the measured global polarization increases with decreasing collision energy \cite{STAR:2021beb,HADES:2022enx}, a behavior that can also be seen in thermal-vorticity-based calculations \cite{Becattini:2016gvu,Karpenko:2016jyx,Li:2017slc,Xie:2017upb}, while modified Cooper--Frye formulations further incorporate thermal-shear and chemical-potential-gradient contributions \cite{Becattini:2013vja,Becattini:2021suc,Fang:2016vpj,Liu:2021uhn,Liu:2020dxg,Wu:2022mkr}.
In addition, different types of polarization are currently under investigation, where local polarizations have been shown to reveal abundant vortical structures and intriguing properties \cite{Pang:2016igs,Xia:2018tes,Becattini:2017gcx,STAR:2019erd,Fu:2021pok,Becattini:2021iol,ALICE:2021pzu,STAR:2023eck,CMS:2025nqr,Chen:2026gka,Liu:2026dio}. Even vortex ring structures, similar to the speculated Mach cones, that might be associated with jets propagating through the hot and dense medium \cite{Betz:2007kg,Lisa:2021zkj,STAR:2025jwc} might be observed. Further, a potential splitting of the polarization between hyperons and anti-hyperons may be related to the strong magnetic fields present in such collisions \cite{Muller:2018ibh,Guo:2019joy,Vitiuk:2019rfv,Xu:2022hql,Shen:2025unr}.

In heavy-ion reactions, the initially large orbital angular momentum (from the incoming nuclei) induces a vorticity in the reaction plane from the beginning of the collision. The subsequent expansion and viscous effects lead to a decrease of the vorticity with time as explicitly calculated in transport models \cite{Jiang:2016woz,Deng:2016gyh,Wei:2018zfb,Deng:2020ygd}. To first approximation, the vorticity is connected to the polarization via $\omega \approx 2\, T \,\mathcal{P}$ \cite{Becattini:2016gvu}, with an average temperature on the hadronization hypersurface  of approximately ${T\approx 150 \ \mathrm{MeV}}$ and $\mathcal{P}$ being the global polarization. 
However, experimental evidence for a time dependence of this kinetic vorticity would open intriguing possibilities to study the time evolution of the system's properties.

In this work, we propose using the different decoupling times of (multi-)strange baryons as a tool to obtain more time resolved information on the evolution of the vorticity in heavy-ion collisions. This is possible because the different cross sections of the hyperon states create a freeze-out time ($t_\mathrm{fr}$) hierarchy: $t_\mathrm{fr}^\Omega<t_\mathrm{fr}^\Xi<t_\mathrm{fr}^\Lambda$. To this end, we will explore the global polarization of $\Lambda$,  $\Xi^-$, and $\Omega^-$ hyperons which have been recently studied by the STAR experiment \cite{STAR:2020xbm,STAR:2026xzz,STAR:2026nys} and in model simulations \cite{Li:2021zwq,Li:2026udm}. 

\begin{figure}[!t]
    \centering
    \includegraphics[width=\linewidth]{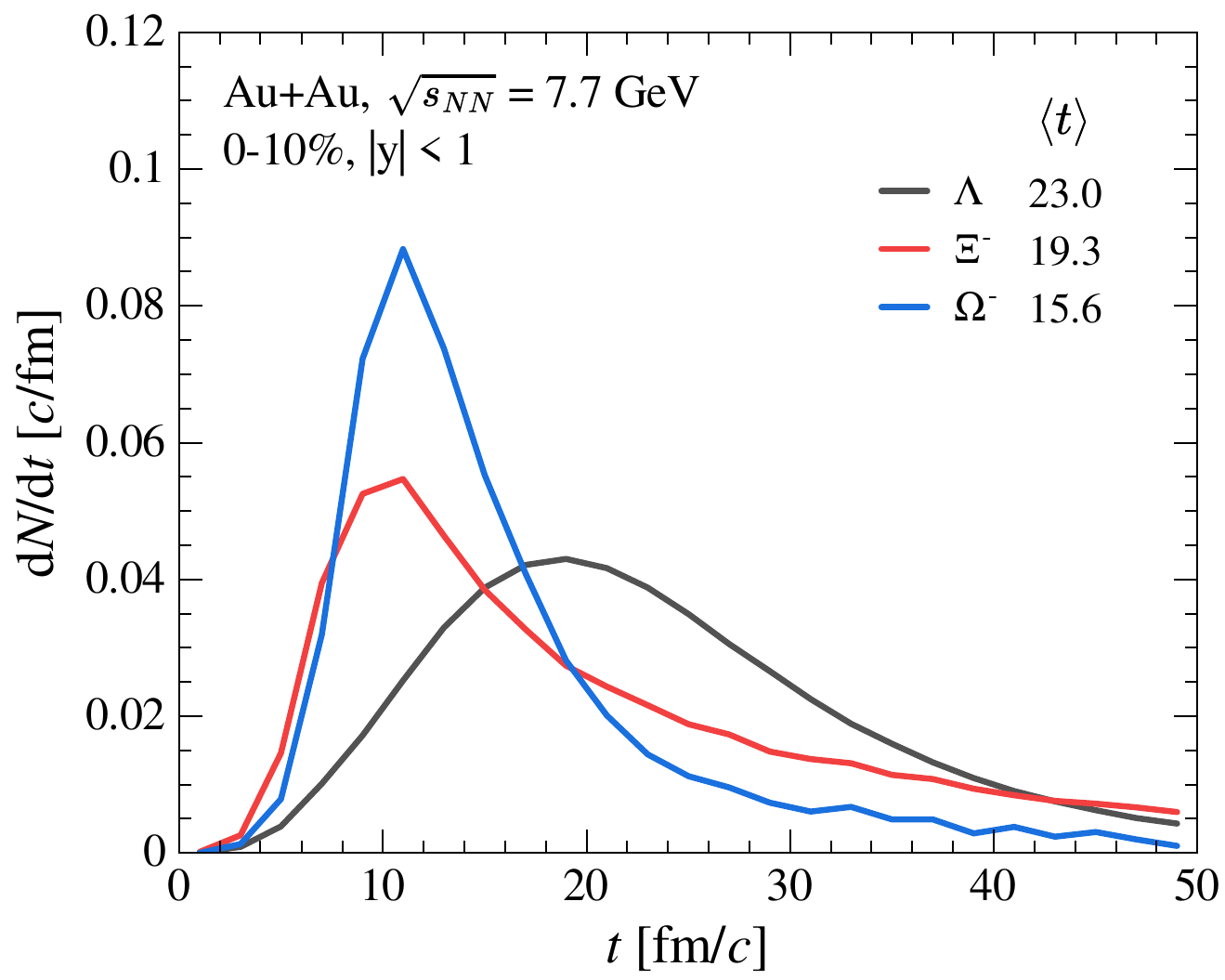}
    \caption{Freeze-out time distribution at midrapidity of $\Lambda$ (black line), $\Xi$ (red line), and $\Omega$ (blue line) hyperons in central (0-10\%) Au+Au reactions at $\sqrt {s_{NN}}=7.7$ GeV. The distributions are normalized to unity. The inlay further shows the average freeze-out times in fm/$c$ for the different hyperon species.}
    \label{fig:dNdt}
\end{figure}

\section{Model}
For the present calculations, we employ the Ultra-relativistic Quantum Molecular Dynamics (UrQMD) model in version 4.0 \cite{Bass:1998ca,Bleicher:1999xi,Bleicher:2022kcu}, which is a relativistic transport approach based on the QMD approach. It includes resonance excitation and decay accompanied by string excitation and fragmentation towards higher energies. Resonances up to masses around 4 GeV are included, where known properties are taken from the Particle Data Group. Here, the hadronic interaction cross sections decrease with increasing strangeness, following the hierarchy $\sigma_{\Lambda}>\sigma_{\Xi}>\sigma_{\Omega}$, e.g., for hyperon-nucleon interactions as $\sigma_{\Lambda N}=34.7$ mb, $\sigma_{\Xi N}=29.3$ mb, and $\sigma_{\Omega N}=24.0$ mb  \cite{Bass:1998ca,Bleicher:1999xi}.

While UrQMD can be used with mean-field potentials, mean fields are not employed in the current investigations to obtain sufficient statistics for producing multi-strange hyperons. The threshold energies to produce $\Lambda$, $\Xi$, and $\Omega$ hyperons are approximately 2.55, 3.25, and 4.10 GeV in pp collisions, respectively. Here we focus on collisions at $\sqrt {s_{NN}}=7.7$ GeV, sufficiently above the threshold energies to avoid complications due to multi-step production channels, which are most relevant near and below threshold. Using the UrQMD model we can trace the history of each particle and obtain the freeze-out information at the last interaction or decay position and time. The centrality in the present work is related to the impact parameter as in~\cite{HADES:2017def}. 

The calculation of the polarization proceeds in different steps similar to previous coarse graining approaches. First, a sufficient number of events in a given (narrow) centrality class are calculated, with output of all hadrons at fixed time steps. Then, for each time step, a spatial grid is used to calculate the local velocity fields and the temperature from the averaged events. This provides a table with velocities $u^\mu (x,t)$ and the temperature $T(x,t)$ at every point in space and time, which then allows to calculate the (thermal) vorticities from Eq.~\eqref{eq:ther_vor} at the individual space-time freeze-out points of each hyperon. For this work, we use natural units, i.e. $\hbar=c=k_B=1$.

\begin{figure}[!t]
    \centering
    \includegraphics[width=\linewidth]{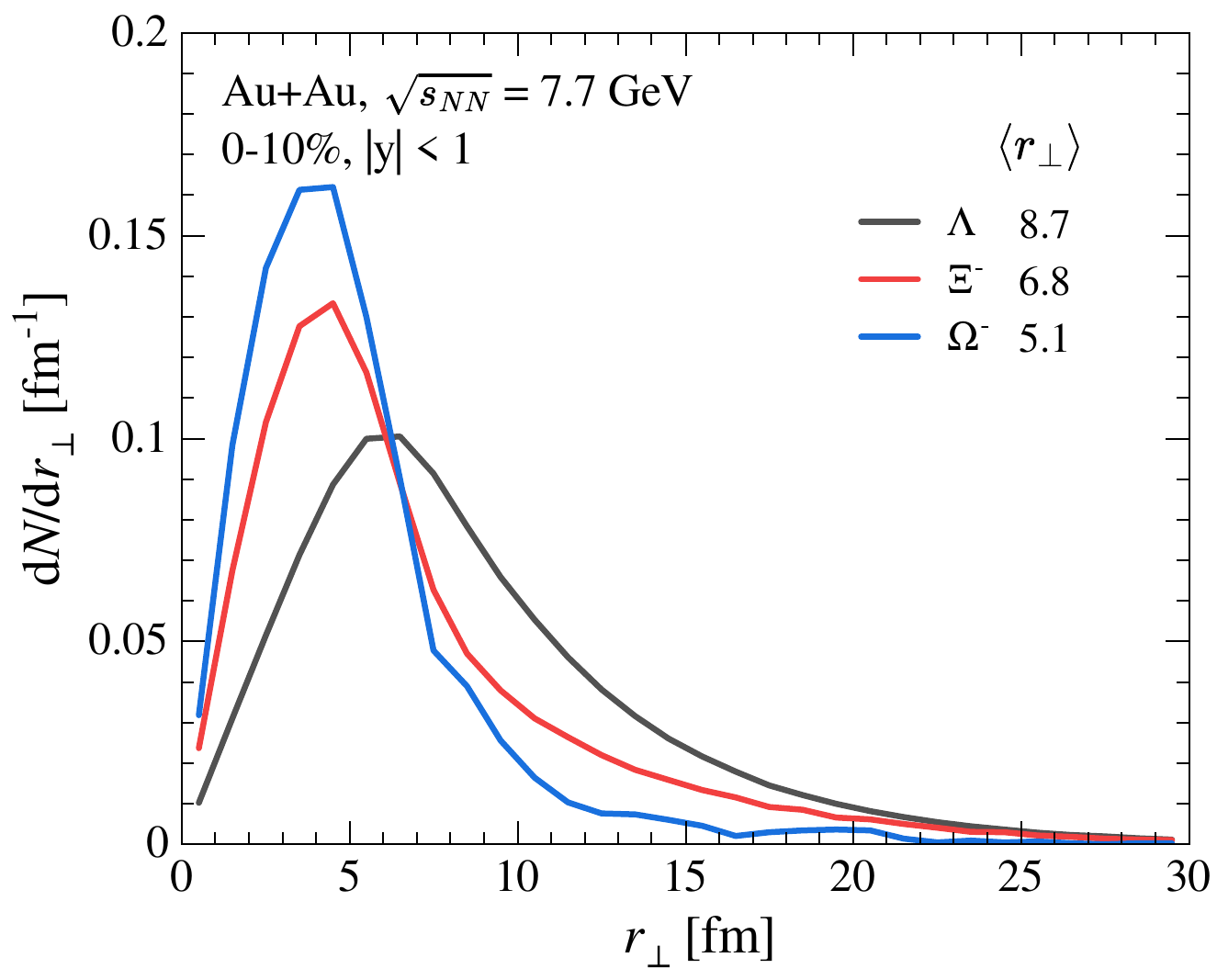}
    \caption{Radial freeze-out position distribution at midrapidity of $\Lambda$ (black line), $\Xi$ (red line), and $\Omega$ (blue line) hyperons in central (0-10\%) Au+Au reactions at $\sqrt {s_{NN}}=7.7$ GeV. The distributions are normalized to unity. The inlay further shows the average transverse freeze-out positions in fm for the different hyperon species.}
    \label{fig:dNdrp}
\end{figure}

\section{Results}
\subsection{Freeze-out radii and times of (multi-)strange baryons}
Let us start by establishing the freeze-out hierarchy among (multi-)strange baryons. Here we follow the idea first presented in \cite{vanHecke:1998yu,Dumitru:1999sf}, namely that the different cross sections of hyperons lead to an ordering of freeze-out times related to the rescattering cross-section difference as $\sigma_{\Lambda}>\sigma_{\Xi}>\sigma_{\Omega}$. In Fig.~\ref{fig:dNdt} we depict the freeze-out time distribution of $\Lambda$, $\Xi^-$,  and $\Omega^-$ hyperons. One observes a clear ordering, indicating that the mean freeze-out times follow the expected hierarchy, $\bar t_{\rm fr}^\Lambda>\bar t_{\rm fr}^{\Xi}>\bar t_{\rm fr}^{\Omega}$. This hierarchy in freeze-out times is also reflected in the transverse freeze-out positions as shown in Fig. \ref{fig:dNdrp}, where we show the distribution of transverse radii $r_\perp=\sqrt{x^2+y^2}$ of $\Lambda$, $\Xi^-$,  and $\Omega^-$ hyperons in Au+Au collisions. As expected, earlier freeze-out times correspond to smaller freeze-out radii.

One can obtain an independent (theoretical and experimental) check of this hierarchy by exploring the effective temperatures of the different (multi-)strange baryons. Typically, e.g.~in a blast wave type model or a hydrodynamic model with Cooper-Frye freeze-out, one would assume that the transverse momentum spectra are given by the thermal temperature of the system plus an additional flow component \cite{Schnedermann:1993ws}. The flow component would then scale with the mass of the hadron, if all hadrons decouple from the flow field at the same time and place. Deviations from this scaling indicate that hadrons decouple at different times from the expanding fireball. To show that this is indeed the case for (multi-)strange baryons we examine the effective temperature obtained from the transverse momentum ($p_T$) spectrum as 
\begin{equation}
    \frac{1}{2\pi p_T}\frac{d^2N}{dp_Tdy}=A \exp\left [ -\frac{m_T^2-m_0 }{T_{\rm eff}} \right],
    \label{eq:pt_spec}
\end{equation}
where the $m_T=\sqrt{p_T^2+m^2}$ is the transverse mass and $T_{\rm eff}$ is the effective temperature. Now $T_{\rm eff}$ can be decomposed into $T_{\rm eff}=T_0+m\beta_t^2$ with $T_0$ and $\beta_t$ being the freeze-out temperature and radial flow velocity. Depending on the assumptions, an additional prefactor of $1/3$ or $1/2$ might appear in front of the mass term in the temperature equation. Here we use the same definition as employed in Ref.~\cite{vanHecke:1998yu}. This choice does not affect the conclusion and only matters if one wants to compare the extracted $\beta_t$. In any case, if a hadron decouples earlier from the system, it should pick up less expansion flow.

\begin{figure}[!t]
    \centering
    \includegraphics[width=1\linewidth]{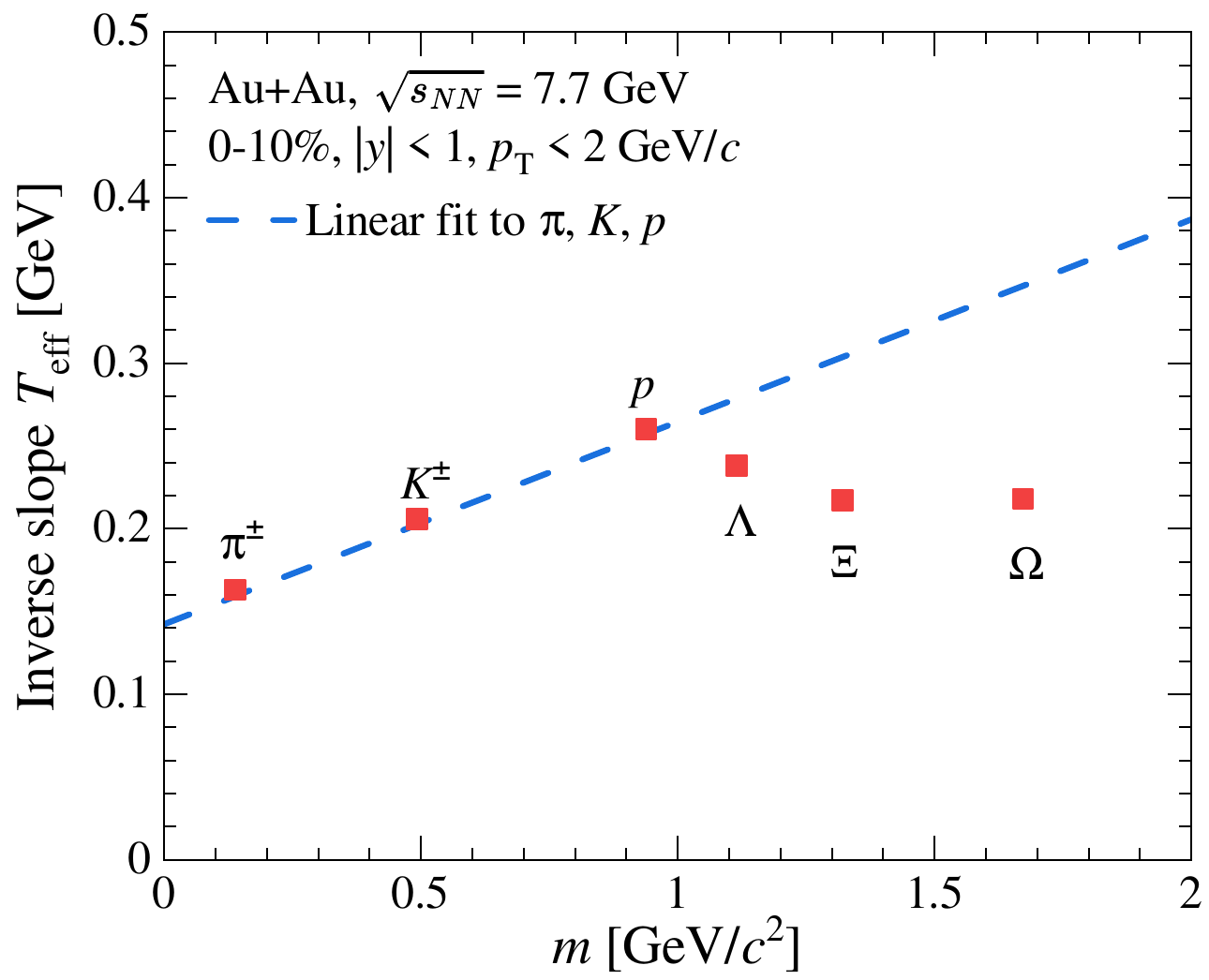}
    \caption{The inverse slope parameter (effective temperature) as a function of particle mass at mid-rapidity in central (0-10\%) Au+Au reactions at $\sqrt {s_{NN}}=7.7$ GeV. The dashed line represents the linear fit to effective temperatures of light hadrons. The value of the temperature is extracted from the $p_T$ spectrum within mid-rapidity and $p_T<2$ GeV/$c$.}
    \label{fig:T_mass}
\end{figure}

In Fig.~\ref{fig:T_mass} we show the inverse slope parameter or effective temperature $T_{\rm eff}$ as a function of particle mass for Pions, Kaons, Protons, $\Lambda$, $\Xi$, and $\Omega$ baryons. The dashed blue line indicates the linear expectation if all particles would decouple at the same time. Indeed, we observe that the light hadrons follow a common radial flow profile, supported by the effective temperature showing a linear increase with the mass. In contrast, (multi-)strange baryons do not follow the flow and have a smaller effective temperature than expected. This indicates that also at this collision energy (multi-)strange baryons freeze out earlier and more on the inside of the system, where radial flow is smaller, inducing a lower effective temperature than for the non-strange hadrons, an observation in line with \cite{vanHecke:1998yu}.

\begin{figure}[!t]
    \centering
    \includegraphics[width=0.98\linewidth]{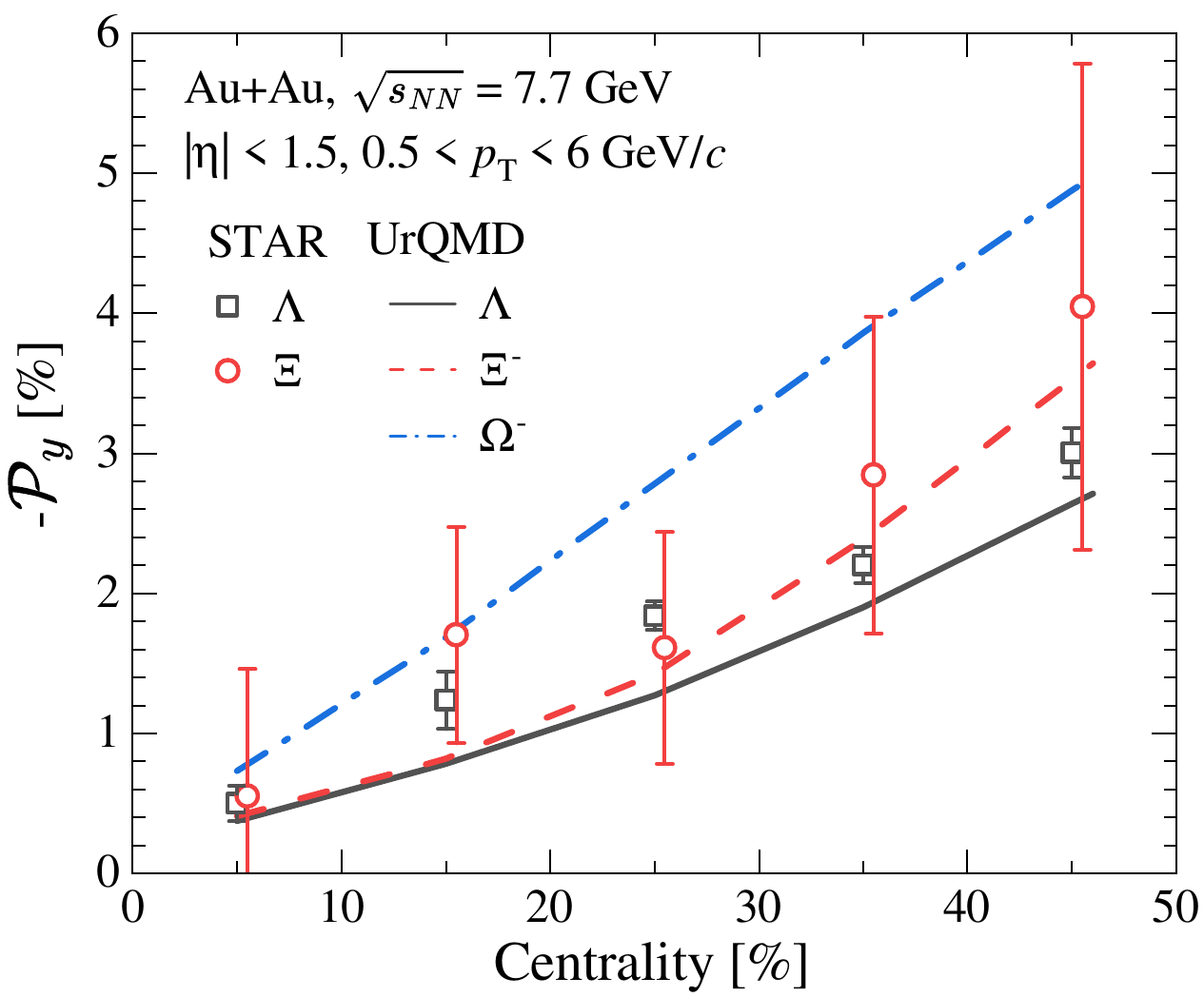}
    \caption{Centrality dependence of the global polarization of $\Lambda$, $\Xi^-$, and $\Omega^-$ hyperons in Au+Au reactions at $\sqrt {s_{NN}}=7.7$ GeV in the pseudorapidity range $|\eta|<1.5$. The lines show the UrQMD calculations. The open symbols show experimental data from the STAR collaboration \cite{STAR:2026nys}.}
    \label{fig:pol_cen}
\end{figure}

\subsection{Global polarization and vorticity}
Having established the freeze-out time hierarchy, let us now turn to the calculation of the spin vector $\mathcal{S}^\mu(x,p)$. For this, we assume approximate local thermal equilibrium, to allow for the use of the thermal vorticity and obtain $\mathcal{S}^\mu(x,p)$ from \cite{Becattini:2013fla}
\begin{equation}
    \mathcal{S}^\mu(x,p) = -\frac{S(S+1)}{6m}(1-n_f)\epsilon^{\mu\nu\rho\sigma}p_\nu\,\varpi_{\rho\sigma}(x),
    \label{eq:spinvector}
\end{equation}
where $x$ and $p$ are the freeze-out space-time position and four-momentum, $S$ and $m$ are the spin quantum number and mass of the particle, and $n_f$ is the Fermi-Dirac distribution function with $1-n_f\approx1$ in heavy-ion collisions \cite{Becattini:2013vja}. The kinetic and thermal vorticity tensors are defined as 
\begin{subequations}
\begin{align}
    \omega_{\mu\nu}&=-\frac{1}{2}\left(\partial_\mu {u_\nu}-\partial_\nu {u_\mu}\right), \label{eq:kine_vor}\\
    \varpi_{\mu\nu}&=-\frac{1}{2}\left(\partial_\mu \frac{u_\nu}{T}-\partial_\nu \frac{u_\mu}{T}\right), \label{eq:ther_vor}
\end{align}
\end{subequations}
with $u^\mu$ and $T$ being the local flow four-velocity and local temperature. Thermal vorticity is determined via coarse-graining using event sets within the same centrality bin. For the transformation from energy density and net-baryon density in the Landau frame to the temperature and flow velocity needed for Eq.~\eqref{eq:ther_vor}, the equation of state from the CMF model \cite{Steinheimer:2026lnk} is used.

In the rest frame of the hyperon, the polarization is obtained by boosting from the spin vector in Eq.~\eqref{eq:spinvector} as 
\begin{equation}
    \boldsymbol{\mathcal{S}}^{ *} = \boldsymbol{\mathcal{S}} - \frac{\mathbf{p}\cdot\boldsymbol{\mathcal{S}}}{p^0(p^0+m)}\,\mathbf{p},
\label{eq:restframe}
\end{equation}
where $(p^0,\mathbf{p})$ is the energy and momentum of the particle.
The masses used for $\Lambda$, $\Xi^-$, and $\Omega^-$ are 1.116, 1.322, and 1.672 GeV/$c^2$, respectively. The global polarization is obtained by projecting onto the global angular momentum direction (as well as the normal vector to the reaction plane) and normalized to the spin quantum number $S$,
\begin{equation}
    \mathcal{P}_H= \frac{\langle\boldsymbol{\mathcal{S}}^{ *}\cdot \boldsymbol{\hat n} \rangle }{S},
\end{equation}
where $\boldsymbol{\hat n}$ denotes the unit normal vector of the reaction plane and $\langle \cdot \rangle$ stands for the average value over all particles in the event sets.

\begin{figure}[t]
    \centering
    \includegraphics[width=0.96\linewidth]{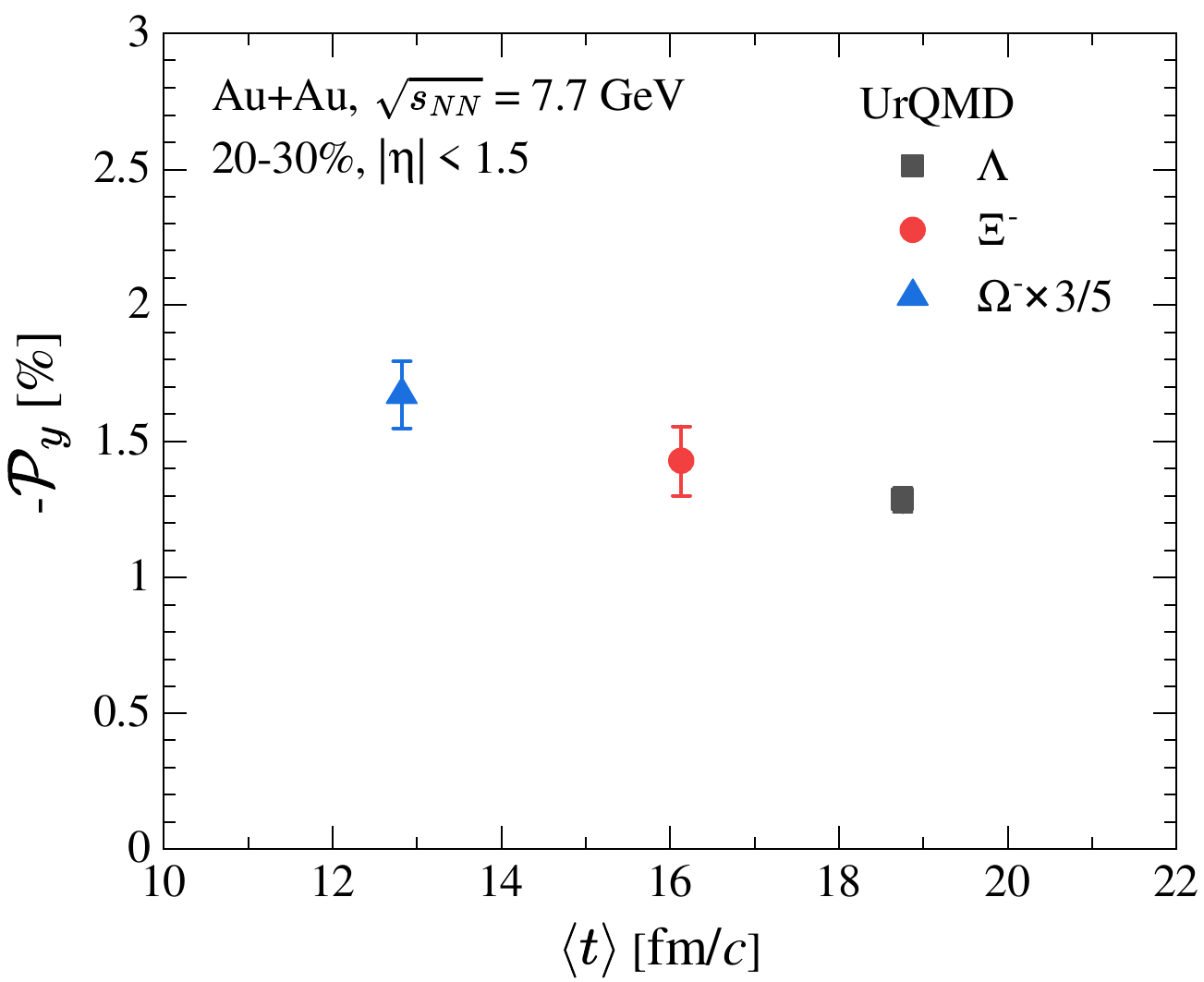} 
    \caption{Global polarization of different multi-strange hyperons as a function of mean freeze-out time in Au+Au reactions at $\sqrt {s_{NN}}=7.7$ GeV for the 20-30\% centrality class and in the pseudorapidity range $|\eta|<1.5$. The error bars correspond to the statistical error. Note that the $\Omega$ polarization has been scaled down by a factor $3/5$ to remove the additional enhancement due to the different spin.}
    \label{fig:pol_t}
\end{figure}

\begin{figure}[t]
    \centering
    \includegraphics[width=1\linewidth]{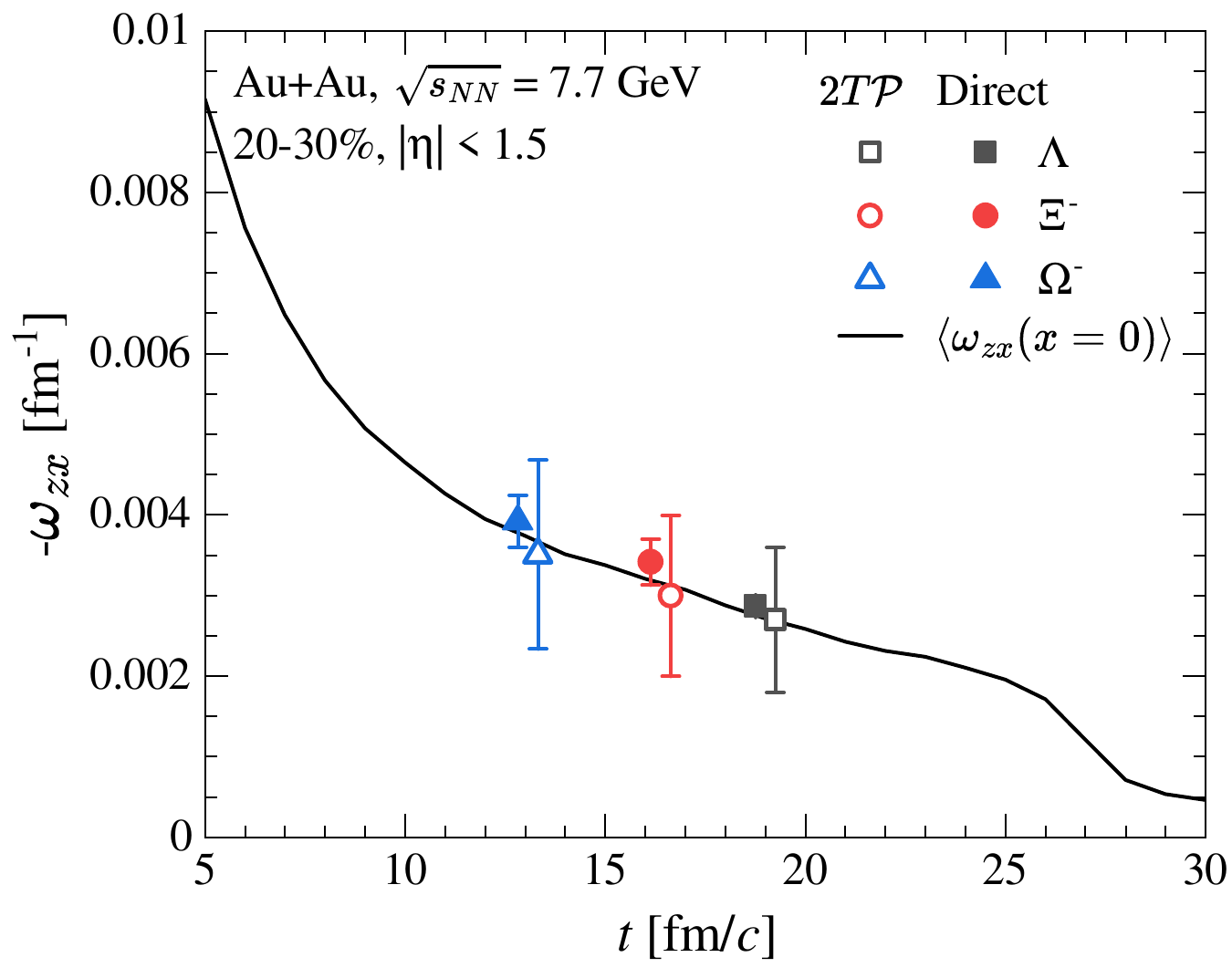}
    \caption{Kinetic vorticity of multi-strange hyperons as a function of time in Au+Au reactions at $\sqrt {s_{NN}}=7.7$ GeV for the 20-30\% centrality class and in the pseudorapidity range $|\eta|<1.5$. The solid line shows the time evolution of the actual kinetic vorticity of the system, calculated from UrQMD. The filled symbols show the kinetic vorticity as a function of the average freeze-out time of the different hyperon species also directly from UrQMD. The open symbols depict the estimated vorticity from the global polarization, at the mean freeze-out time, using Eq.~\eqref{eq:de_vor} where the error bars indicate a reasonable range of average freeze-out temperatures from $80$ MeV to $150$ MeV to be used in the conversion of Eq.~\eqref{eq:de_vor}. }
    \label{fig:vor_t}
\end{figure}

Figure~\ref{fig:pol_cen} shows the centrality dependence of the global polarization of $\Lambda$, $\Xi^-$, and $\Omega^-$ hyperons in Au+Au reactions at $\sqrt {s_{NN}}=7.7$ GeV with the same kinematic cuts as in the experiment. The global $\Xi$ polarization data in Fig.~\ref{fig:pol_cen} combine two different measurements from STAR \cite{STAR:2026nys}. Note, that the polarization of the $\Omega^-$ hyperon includes an additional factor of $5/3$ (which comes from the higher spin).  As expected the observed polarization increases towards more peripheral collisions. The overall agreement between calculation and the data is very good.
Interestingly, the model calculations show a clear hierarchy among hyperon species: $\mathcal{P}_{\Omega^-}>\mathcal{P}_{\Xi^-}>\mathcal{P}_\Lambda$ at fixed centrality which increases towards more peripheral collisions. Unfortunately, the experimental error bars are currently too large to confirm this prediction.

We suggest that this hierarchy in polarization arises from the different emission times of the different hyperon species, as discussed above. This becomes clear when one orders the hyperons according to their average emission times as shown in Fig.~\ref{fig:pol_t}. It is important to scale out the additional enhancement of the polarization of the $\Omega$ due to the fact that the spin, $S_\Omega=3/2$, is higher than that of the other hyperons considered here as $S_\Lambda= S_\Xi = 1/2$. This is done by applying a factor $3/5$ to the $\Omega$ polarization in the following analysis.  The observed (scaled) polarizations are clearly linked to the emission times and constitute a way to access the time evolution of the polarization. 

Finally, we can use the (average freeze-out) time dependence established by the freeze-out dynamics of the hyperons to infer the time dependence of the vorticity. This is important information as it links the observed polarization to the dynamics of the model calculations. 
In Fig.~\ref{fig:vor_t} we show the derived and simulated vorticities for the different hyperon species. The two different methods compared in Fig.~\ref{fig:vor_t} are obtained in the following ways: Firstly (shown as open symbols), one can invert the polarization calculation approximately to obtain the $\omega_{zx}$ component, assuming that this component is the leading one. Then we get \cite{Becattini:2016gvu}
\begin{equation}
    \omega \approx 3\, T \, \mathcal{P}_H / (S+1).
    \label{eq:de_vor}
\end{equation}
Also, the average kinetic vorticity is written as $\omega\approx 2\,T\,\mathcal{P}$ for spin-1/2 hyperons and a prefactor of $3/5$ is applied to it for spin-3/2 hyperons. The derived vorticity in Eq.~\eqref{eq:de_vor} is calculated from the polarization which is experimentally available. The mean temperatures of the hyperons at decoupling are available in the UrQMD simulation. They are $\bar T _\Lambda=0.085\mathrm{~GeV},  \bar T _\Xi=0.103  \mathrm{~GeV}, \bar T _\Omega=0.114 \mathrm{~GeV}$ for Au + Au collision in the 20-30\% centrality range. As expected the freeze-out temperatures are in the reasonable range and increase with strangeness, due to the earlier decoupling. Note that these temperatures are local freeze-out temperatures in the rest frame of the cell and differ from the effective temperatures shown in Fig.~\ref{fig:T_mass}, which include the flow. However, the freeze-out temperature is not measured directly and thus introduces some uncertainty. To estimate this uncertainty, we added error bars to the open symbols indicating a lower and upper bound for the freeze-out temperature of $T_\mathrm{fr}=0.08-0.15$ GeV in Fig.~\ref{fig:vor_t}. A more detailed experimental data analysis e.g.~with fits to individual hyperon species might provide tighter constraints on the emission temperature and will allow to reduce the uncertainty from the temperature determination.  

Secondly, we calculate the average kinetic vorticity directly from UrQMD and plot it as a function of the average freeze-out time of the corresponding hyperons (filled symbols). Here, the error bars indicate the statistical errors only as all the information is given in the simulations. As one can see, the exact calculations closely track the estimates using an average temperature.
 
For comparison, the solid line in Fig.~\ref{fig:vor_t} shows the time dependence of the average kinetic vorticity weighted with the local energy density at $x=0$, which is in line with the results from Ref.~\cite{Deng:2020ygd}. It further confirms that the vorticity is time-dependent and decreases with time. 

\section{Discussion and outlook}
We have shown that the splitting of the observed polarization of (multi-)strange hyperons by the STAR Collaboration could be attributed to the different freeze-out times of the hyperons. The freeze-out time hierarchy due to different cross sections is obtained as $\bar t_\mathrm{fr}^\Omega<\bar t_\mathrm{fr}^\Xi< \bar t_\mathrm{fr}^\Lambda$. 

Establishing this hierarchy allowed us to relate the observed polarizations of the different hyperons to average freeze-out times, which in turn opens a window to explore the time evolution of vorticity and gives important information to constrain the model dynamics and the equation of state.  

This approach might be driven even further in the future by scrutinizing the heavy-flavor baryon $\Lambda_c$. Due to its even smaller interaction cross section in hadronic matter, it decouples even earlier and may therefore reveal the early vorticity directly after hadronization.

\section*{Acknowledgments}
This work was supported in part by the National Key Research and Development Project of China under Grant No.~2024YFA1612500, the National Natural Science Foundation of China under Grants No.~12422509, No.~12375121, No.~12625501, No.~124B2102, No.~12688101 and No.~12547102, and the STCSM under Grant No.~23590780100 and 23JC1400200. 
D.-N.~Liu is also supported by the China Scholarship Council under Grant No.~202506100099. The computations in this research were performed using the CFFF platform of Fudan University.  

\bibliography{refs}

\end{document}